\documentclass[superscriptaddress,reprint,amsmath,amssymb,aps,prl,twocolumn,a4paper,floatfix]{revtex4-1}

\usepackage{amsmath,gensymb,textcomp,bm,dcolumn,eurosym,array,tabu,multirow,nicefrac,color,subfigure,graphicx,upgreek}
\usepackage[colorlinks, linkcolor=blue, citecolor=blue, urlcolor=blue, breaklinks=true]{hyperref}
\usepackage{amsmath,epsfig,amssymb,subfigure,bm,dsfont}
\usepackage{mathpazo,times} 

\newcommand{\ket}[1]{\lvert #1 \rangle}
\newcommand{\braket}[2]{\langle #1 \vert #2 \rangle}

\usepackage[subsectionbib]{bibunits}
\usepackage{graphicx}
\usepackage{bm,MnSymbol}
\usepackage{units}
\usepackage{psfrag}
\usepackage{float}
\usepackage{lipsum}
\usepackage{color}
\usepackage[switch]{lineno}
\begin{document}
\title{Quantum swept-source optical coherence tomography tailored for ultrahigh precision and wide dynamic range}

\author{Yunhao Yao}
\affiliation{School of Electronic and Optical Engineering, Nanjing University of Science and Technology, Nanjing 210094, China}
\author{Hanyao He}
\affiliation{School of Electronic and Optical Engineering, Nanjing University of Science and Technology, Nanjing 210094, China}
\author{Xishang Shi}
\affiliation{School of Electronic and Optical Engineering, Nanjing University of Science and Technology, Nanjing 210094, China}
\author{Feng Wang}
\affiliation{School of Electronic and Optical Engineering, Nanjing University of Science and Technology, Nanjing 210094, China}
\author{Yuanyuan Chen}
\email{yuanyuanchen@njust.edu.cn}
\affiliation{School of Electronic and Optical Engineering, Nanjing University of Science and Technology, Nanjing 210094, China}
\author{Qian Chen}
\affiliation{School of Electronic and Optical Engineering, Nanjing University of Science and Technology, Nanjing 210094, China}
\affiliation{School of Information and Communication Engineering, North University of China, Taiyuan 030051, China}
\author{Xiubao Sui}
\email{sxb@njust.edu.cn}
\affiliation{School of Electronic and Optical Engineering, Nanjing University of Science and Technology, Nanjing 210094, China}

\begin{abstract}
Hong-Ou-Mandel (HOM) interferometry holds great promise for quantum sensing and optical coherence tomography, yet it suffers from an inherent trade-off between measurement precision and ambiguity-free dynamic range. Although spectrally resolved HOM interferometry can circumvent this limitation beyond the single-photon coherence time, measurements within the sub-coherence-time regime remain fundamentally constrained. Specifically, conventional HOM dips span the entire coherence-time envelope with limited timing resolution, whereas fixed frequency-entangled schemes enhance precision at the expense of a severely restricted dynamic range due to rapid quantum beating oscillations. Here, we demonstrate quantum swept-source optical coherence tomography to break this trade-off within the sub-coherence-time regime. By employing a color-entangled biphoton source with continuously tunable frequency detuning, our probe state reaches the ultimate quantum Cram\(\acute{e}\)r-Rao bound, governed by the single-photon temporal bandwidth and the maximal tunable spectral range. Simultaneously, sweeping the difference frequency allows deterministic phase unwrapping, preserving an ambiguity-free dynamic range across the coherence time. Experimentally, we realize the quantum swept-source via temperature-tuned spontaneous parametric down-conversion in cascaded type-II nonlinear crystals, and incorporate Fisher information analysis with maximum likelihood estimation to achieve optimal precision even under realistic photon loss and imperfect interference visibility. Our results establish a practical pathway toward simultaneously achieving ultrahigh temporal resolution and a wide dynamic range, offering new capabilities for quantum metrology and spectral-temporal biphoton engineering.
\end{abstract}
\maketitle

\section{Introduction}
Photonic quantum technologies offer transformative tools across a wide range of fields, including secure cryptography \cite{gisin2002quantum,pirandola2015advances}, quantum sensing \cite{degen2017quantum}, and quantum computing \cite{spring2013boson}, to name but a few. Hong-Ou-Mandel (HOM) interference is a prototypical quantum phenomenon that lacks any counterpart in classical optics \cite{hong1987measurement,bouchard2021two}. It states the fact that two identical photons arriving simultaneously at the separate input ports of a balanced unitary beam splitter bunch into a common output port as a consequence of their bosonic nature and the conventional lossless beam splitter. Conversely, if the input photons are distinguishable or in mixed states, their bunching probability directly reflects their degree of indistinguishability or purity. This fundamental behavior underpins a broad spectrum of quantum information processing tasks, ranging from the characterization of identical single-photon emitters \cite{santori2002indistinguishable}, photonic Bell-state measurements for entanglement swapping \cite{pan1998experimental,halder2007entangling}, quantum teleportation \cite{luo2020experimental,pan2012multiphoton}, and engineering of high-dimensional entangled states \cite{zhang2016engineering,chen2021temporal}.

HOM interferometry also holds immense promise for sensing protocols that require precise determination of optical delays \cite{chen2019hong,kaiser2018quantum}. When the relative arrival time of two photons is scanned, the coincidence rate exhibits a characteristic dip, whose width is governed by the single-photon coherence time. Crucially, unlike conventional interferometers based on first-order interference, HOM interference is inherently insensitive to relative optical phase fluctuations \cite{abouraddy2002quantum,nasr2003demonstration}. As a result, a HOM interferometer maintains high stability even when path-length variations occur on the wavelength scale. These advantages have resulted in proposals for HOM-based time delay sensors with an ultrahigh timing resolution and protocols such as quantum optical coherence tomography that benefit from other quantum features, such as the cancellation of some deleterious dispersion effects \cite{nasr2003demonstration,lopez2012coherence,yepiz2019interference,ibarra2020experimental,okamoto2022entanglement}.

However, a fundamental challenge in HOM interferometry lies in the inherent trade-off between measurement precision and ambiguity-free dynamic range \cite{ou1988observation,hong1987measurement,lyons2018attosecond}. While spectrally resolved HOM interferometry can circumvent this limitation by leveraging ultra-high-resolution spectrometers or monochromators, it strictly requires the minimum measurable time delay to exceed the single-photon coherence time so that distinguishable spectral interference fringes can form \cite{yepiz2020spectrally,chen2023spectrally,brooks2026optical}. Consequently, within the sub-coherence-time regime, this fundamental trade-off remains unresolved. Specifically, the conventional HOM dips span the entire coherence-time dynamic range but suffer from limited precision, whereas fixed frequency-entangled HOM schemes dramatically enhance measurement precision at the expense of severely restricting the unambiguous dynamic range caused by rapid quantum beating oscillations \cite{chen2019hong,lualdi2025fast}. Thus, achieving both ultrahigh precision and a wide dynamic range simultaneously within the single-photon coherence time still remains a critical technical challenge.

\begin{figure}[!htbp]
\centering
\includegraphics[width=1\linewidth]{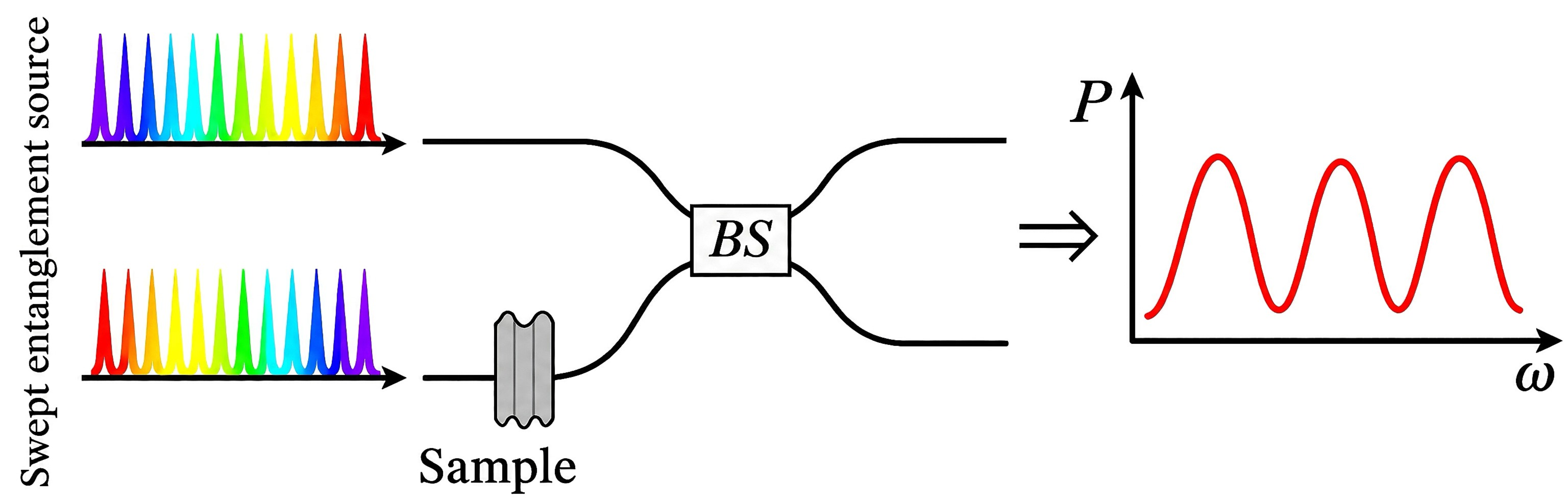}
\vspace{-2mm}
\caption{Conceptual paradigm of QSSOCT. A swept entanglement source generates color-entangled photon pairs, whose difference frequency is continuously tuned across a broad spectral range. One photon passes through the sample, acquiring an unknown relative optical time delay \(\tau \), before interfering with its twin photon at a balanced beam splitter. Recording the coincidence probability \(P\) as a function of the swept frequency detuning reveals sinusoidal quantum beating fringes, whose oscillation period directly encodes \(\tau \) and enables deterministic phase unwrapping across the coherence-time envelope.}
\label{figure_1}
\end{figure}
In this work, we demonstrate the quantum swept-source optical coherence tomography (QSSOCT) to break this trade-off between ultrahigh precision and ambiguity-free dynamic range within the sub-coherence-time regime. By utilizing a tunable frequency-entangled probe state \cite{ramelow2009discrete}, our approach reaches the ultimate quantum Cram\(\acute{e}\)r-Rao precision bound of \(\delta\tau = 1/\sqrt{N(4\sigma_\tau^2 + \sigma_\omega^2)}\), which is governed by the single-photon coherence time \(\sigma _{\tau }\) and the maximum tunable spectral range \(\sigma _{\omega }\). Building on an optimal measurement-and-estimation strategy, QSSOCT allows to recovery this theoretical precision limit. Furthermore, we perform a Fisher information analysis to identify the optimal operating points under realistic experimental conditions, enabling adaptive modulation to achieve the optimal precision and accuracy even in the presence of imperfect experimental conditions. At the same time, while periodic biphoton beat-note oscillations normally narrow the unambiguous dynamic range, our continuously tunable frequency entanglement enables deterministic phase unwrapping, leaving the wide dynamic range across the coherence-time envelope intact. Together, these results demonstrate an effective strategy for surpassing conventional temporal resolution limits while preserving a broad, ambiguity-free dynamic range, opening new avenues for fully harnessing biphoton spectral-temporal wave functions in quantum metrology and quantum information processing \cite{gerrits2015spectral,jin2015spectrally,orre2019interference,tischler2016quantum}.

\begin{figure*}[!htbp]
\centering
\includegraphics[width=0.8\linewidth]{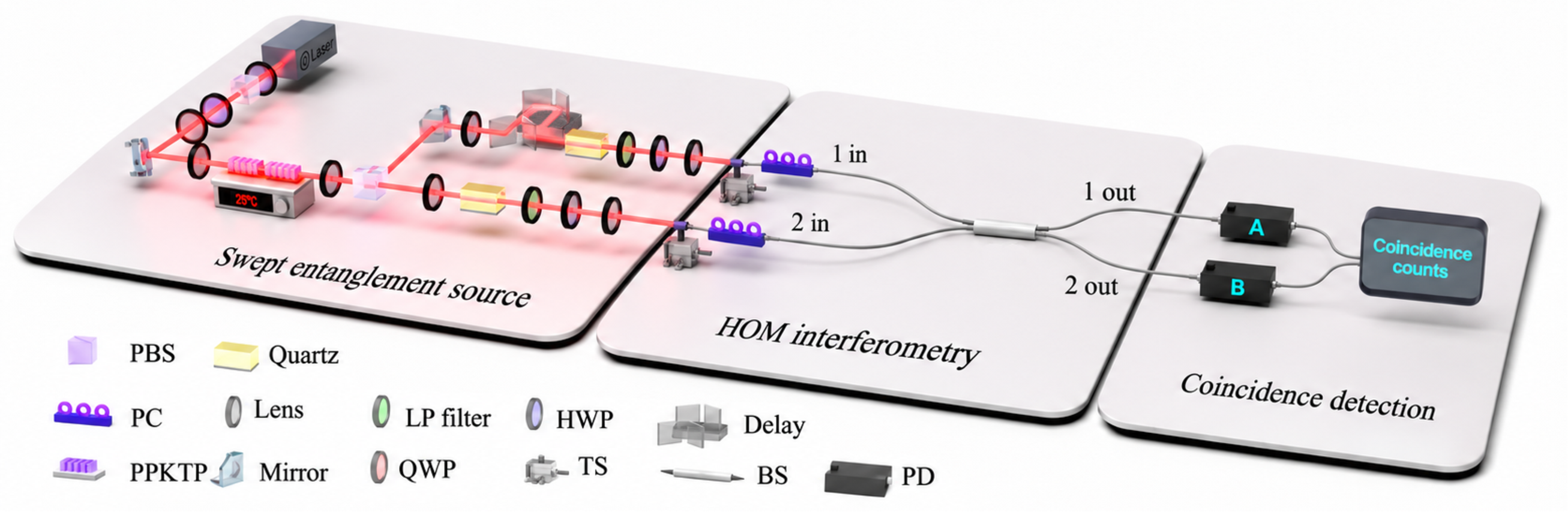}
\vspace{-2mm}
\caption{Experimental setup for QSSOCT. In the swept entanglement source, a continuous-wave pump laser passes through a HWP and a PBS to balance the pumping of two cascaded type-II PPKTP crystals with mutually orthogonal optical axes, generating temperature-tunable color-entangled photon pairs via spontaneous parametric down-conversion. A LP filter blocks the residual pump beam, and quartz crystals compensate for temporal walk-off. In the HOM interferometer, the orthogonally polarized signal and idler photons are separated by a PBS, with one arm directed through a motorized translation stage to introduce a controllable relative time delay \(\tau \), before both photons are recombined at a balanced beam splitter via polarization controllers. Finally, photons emerging from the two output ports are collected by single-photon detectors for coincidence counting. HWP, half-wave plate; QWP, quarter-wave plate; PBS, polarizing beam splitter; PPKTP, periodically poled potassium titanyl phosphate; LP filter, long-pass filter; TS, translation stage; PC, polarization controller; BS, beam splitter; PD, single-photon detector.}
\label{figure_2}
\end{figure*}
\section{Cram\(\acute{e}\)r-Rao bound of swept-source HOM interferometry}
Let us search for the ultimate limits to the precision of a quantum swept-source HOM sensor as shown in Fig. \ref{figure_1}. While the common case in HOM interferometry is to consider signal and idler photons with the same central frequency \cite{giovannetti2011advances}, we prepare the color entanglement source with tunable frequency detuning, where difference frequencies of paired photons is larger than the frequency bandwidth of single photons. Thus, the state of interest can be expressed as
\begin{equation}
\begin{split}
\ket{\Psi(\tau)}=&\frac{1}{\sqrt{2}}\int d\omega f(\omega)[\exp^{i\Delta\tau}a_1^\dag(\omega_1)a_2^\dag(\omega_2)\\
&+a_1^\dag(\omega_2)a_2^\dag(\omega_1)]\ket{vac},
\end{split}
\end{equation}
where \(\omega_{1/2}\) are well separated frequency bins embedded in a quantum entangled state, \(\Delta=|\omega_s-\omega_i|\) is the difference frequency of color-entangled photons, and \(f(\omega)\) is the Gaussian spectral amplitude function that fulfills the normalization condition as \(\int_d\omega |f(\omega)|^2=1\), \(\tau\) is the time delay of interest that may occur due to an imbalanced between two photons. Irrespective of the specifics of the final measurement step, a fundamental limit for the precision of estimation can be achieved as \(\delta\tau\geq1/\sqrt{NQ}\), where \(Q=\braket{\frac{\partial\Psi(\tau)}{\partial\tau}}{\frac{\partial\Psi(\tau}{\partial\tau}}-|\braket{\Psi(\tau)}{\frac{\partial\Psi(\tau)}{\partial\tau}}|^2\) \cite{braunstein1994statistical}. Following the analogous analyses, this particular probe state enables us to achieve the quantum Cram\(\acute{e}\)r-Rao bound as \(\delta\tau\geq1/\sqrt{N(4\sigma_\tau^2+\sigma_\omega^2)}\), where \(\sigma_t\) denotes the RMS (root mean square) bandwidth of single photons, \(\sigma_\omega\) denotes the spectral range of tunable entanglement source \cite{lyons2018attosecond,chen2019hong}. Namely, while our scheme use the color entangled photons with a wide range of spectral separation, the estimation precision is limited by the maximal difference frequency, which equals to the spectral range of quantum swept-source.

Then, these paired photons are routed into the opposite input ports of a balanced beam splitter. The unitary matrix of this beam splitter transforms the biphoton state to $\ket{\Psi(\tau)}\rightarrow\ket{\psi_A(\tau)}+\ket{\phi_B(\tau)}$, where $\ket{\psi_A(\tau)}$ and $\ket{\phi_B(\tau)}$ correspond to the events that two photons emerge in opposite and identical output ports, respectively \cite{scott2020beyond,triggiani2023ultimate}. Thus, the normalized coincidence detection probability $P_c(\tau)=|\braket{\Psi(\tau)}{\psi_A(\tau)}|^2$ can be written as
\begin{equation}
\begin{split}
P_c(\Delta,\tau)=&\frac{1}{2\sqrt{2\pi}\sigma_\omega}[1+\cos(\Delta\tau+\varphi_\omega)\\
&\times\exp(-2\sigma_t^2\tau^2)]\exp(-\frac{\Delta^2}{2\sigma_\omega^2}),
\end{split}
\end{equation}
where \(\Delta\) is the difference frequency of two well-separated center frequency bins, \(\varphi_\Delta\) represents the wavelength-dependent phase shift. In the case of a real HOM interferometer, that is subject to photon loss \(\gamma\) and imperfect experimental visibility \(\alpha\), there are three possible measurement outcomes; either both photons are detected, one photon is detected, or no photon detected. Their corresponding probability distributions read
\begin{widetext}
\begin{equation}
\begin{split}
P_2(\Delta,\tau)=&\frac{(1-\gamma)^2}{2\sqrt{2\pi}\sigma_\omega}[1+\alpha\cos(\Delta\tau)\exp(-2\sigma_t^2\tau^2)]\exp(-\frac{\Delta^2}{2\sigma_\omega^2}),\\
P_1(\Delta,\tau)=&\frac{(1-\gamma)^2}{2\sqrt{2\pi}\sigma_\omega}[\frac{1+3\gamma}{1-\gamma}-\alpha\cos(\Delta\tau)\exp(-2\sigma_t^2\tau^2)]\exp(-\frac{\Delta^2}{2\sigma_\omega^2}),\\
P_0(\Delta,\tau)=&\gamma^2,
\end{split}
\end{equation}
\end{widetext}
where subscripts 0, 1, and 2 denote the number of detectors that click, corresponding to total loss, bunching and coincidence, respectively. The outcome probabilities in this measurement can be used to construct an estimator for the value of \(\tau\) \cite{lyons2018attosecond}.

For any such estimator, classical estimation theory states standard deviations is lower bounded by
\begin{equation}
\delta\tau_{CR}=\frac{1}{(NF_\tau)^{1/2}},
\end{equation}
where the Fisher information \(F_\tau\) reads
\begin{equation}
\begin{split}
F_\tau=&\int_{-\infty}^{\infty}\frac{(\partial_\tau P_2(\Delta,\tau))^2}{P_2(\Delta,\tau)}+\frac{(\partial_\tau P_1(\Delta,\tau))^2}{P_1(\Delta,\tau)}\\
&+\frac{(\partial_\tau P_0(\Delta,\tau))^2}{P_0(\Delta,\tau)}d\Delta.
\end{split}
\end{equation}
This value is tied to a particular quantum state and a specific measurement strategy. In a specific experiment, the Fisher information quantifies the information that a particular measurement can reveal about the unknown parameter of interest. Evaluating the Fisher information for this set of probabilities, we find that
\begin{widetext}
\begin{equation}
F(\tau)=\frac{\alpha^2(1-\gamma)^2}{\sqrt{2\pi}\sigma_\omega}\int_{-\infty}^{\infty}\frac{[\Delta\sin(\Delta\tau)+4\sigma_\tau^2\tau\cos(\Delta\tau)]^2\exp(-\frac{\Delta^2}{2\sigma_\omega^2}-4\sigma_\tau^2\tau^2)}{[1+\alpha\cos(\Delta\tau)\exp(-2\sigma_\tau^2\tau^2)][\frac{1+3\gamma}{1-\gamma}-\alpha\cos(\Delta\tau)exp(-2\sigma_\tau^2\tau^2)]}d\Delta,
\end{equation}
\end{widetext}
which is undefined at the position of \(\tau=0\) in the ideal experimental environment. We find that its upper bound is achieved in ideal case (\(\gamma=0\), \(\alpha=1\)) as
\begin{equation}
F(\tau)\geq 4\sigma_\tau^2+\sigma_\omega^2.
\end{equation}
In the case of zeros loss and perfect visibility we recover the Quantum Cram\(\acute{e}\)r Rao Bound, thus confirming that the measurement strategy is indeed optimal \cite{chen2019hong}. Therefore, we have demonstrated that this QSSOCT approach allows for the same ultrahigh precision as those temporally-resolved and spectrally-resolved HOM interferometry based on degenerate photons embedded in color-entanglement. On the other side, while the common HOM interferometry faces the significant challenge of trade-off between measurement precision and unambiguous dynamic range, QSSOCT can scan the frequency such that the wrapped phase can be unwrapped, and thus provide a method for simultaneously achieving ultrahigh precision and wide dynamic range.

\begin{figure*}[!htbp]
\centering
\includegraphics[width=1\linewidth]{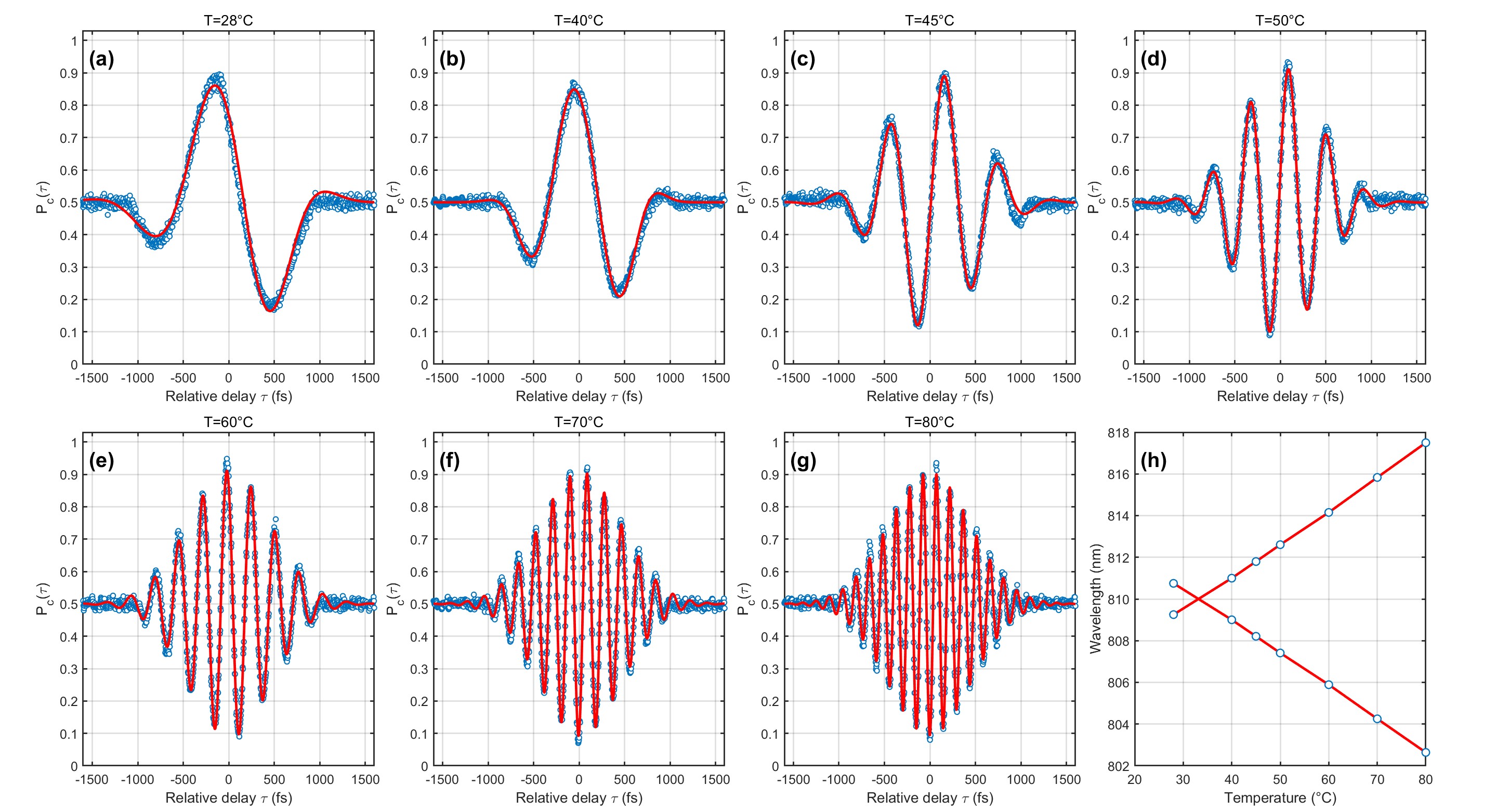}
\vspace{-2mm}
\caption{Characterization of the temperature-tunable color-entangled photon source via temporally resolved HOM interferometry. (a-g) Normalized coincidence probability \(P_c(\tau)\) as a function of the relative time delay \(\tau \) measured at crystal phase-matching temperatures of \(T = 28^\circ\text{C}\), \(40^{\circ }\text{C}\), \(45^{\circ }\text{C}\), \(50^{\circ }\text{C}\), \(60^{\circ }\text{C}\), \(70^{\circ }\text{C}\), and \(80^{\circ }\text{C}\), respectively. Blue dots represent experimental data and red curves show theoretical predictions, exhibiting sinusoidal quantum beating oscillations within the coherence-time envelope, where the beating frequency increases with temperature. (h) Measured central wavelengths of the down-converted signal (upper branch) and idler (lower branch) photons extracted from the beating periods as a function of crystal temperature. The linear fits demonstrate a bijective relationship between the difference frequency \(\Delta \) and temperature \(T\), enabling continuous swept-source operation.}
\label{figure_3}
\end{figure*}
\section{Experimental implementation of swept-source HOM interferometry}
The photon pairs are generated by using spontaneous parametric down-conversion pumped with a continuous-wave pump laser as shown in Fig. \ref{figure_2}. Since the difference frequencies of down-converted photons typically exceed the spectral bandwidth of the pump photons, well-separated frequency bins arises quite naturally as a direct result of energy conservation \cite{kwiat1999ultrabright}. In order to prepare frequency entanglement, two nonlinear crystals with type-II phase matching are placed in sequence, wherein the optical axis of the second crystal is rotated by \(90^\degree\) with respect to the first. Therefore, the balanced pumping of two crystal in equal probability amplitudes for SPDC emission \(\ket{H,\omega_p}\rightarrow\ket{H,\omega_s}\ket{V,\omega_i}\) in the first crystal, or \(\ket{V,\omega_p}\rightarrow\ket{V,\omega_s}\ket{H,\omega_i}\) in the second crystal, where \(H\) and \(V\) denote horizontal and vertical polarizations, and \(\omega_{p/s/i}\) represent the center frequencies of pump, signal and idler photons \cite{steinlechner2014efficient,chen2020verification,kaneda2019direct}. This created frequency-entangled state can be expressed as
\begin{equation}
\ket{\Psi}\rightarrow\frac{1}{\sqrt{2}}(\ket{\omega_s}\ket{\omega_i}-\ket{\omega_i}\ket{\omega_s})\otimes\ket{H}\ket{V}.
\end{equation}
Then, a polarizing beam splitter is used to map the orthogonally polarized photon pairs into the distinct input ports of a balanced beam splitter. The coincidence detection can be identified between two single-photon detectors at opposite output ports of the beam splitter, and the arriving time of one of the paired photon is scanned by using a translation stage, which thus constitutes a HOM interferometry.

As shown in Fig.3, the temporally resolved HOM interference pattern behaves as a sinusoidal oscillation within the coherence time envelope, whose period is determined by difference frequency of color-entangled photons. It reveals that the coherence time is approximately 1.07ps, corresponds to a single-photon frequency bandwidth of 0.41THz. As shown in Fig. \ref{figure_3}\textcolor{blue}{(a-g)}, by heating the nonlinear crystal to different temperatures, the corresponding difference frequencies can be calculated from temporally resolved HOM interference pattern as 0.69THz (T=28\(^\degree\)C), 0.91THz (T=40\(^\degree\)C), 1.64THz (T=45\(^\degree\)C), 2.37THz (T=50\(^\degree\)C), 3.78THz (T=60\(^\degree\)C), 5.29THz (T=70\(^\degree\)C), and 6.79THz (T=80\(^\degree\)C). Following the curve fitting for these parameters, Fig. \ref{figure_3}\textcolor{blue}{(h)} shows that the difference frequency increases linearly with respect to the phase matching temperature. Namely,  difference frequency and temperature have a bijective relationship such that quantum swept-source can be achieved by gradually tuning the phase matching temperature.

\begin{figure*}[!htbp]
\centering
\includegraphics[width=1\linewidth]{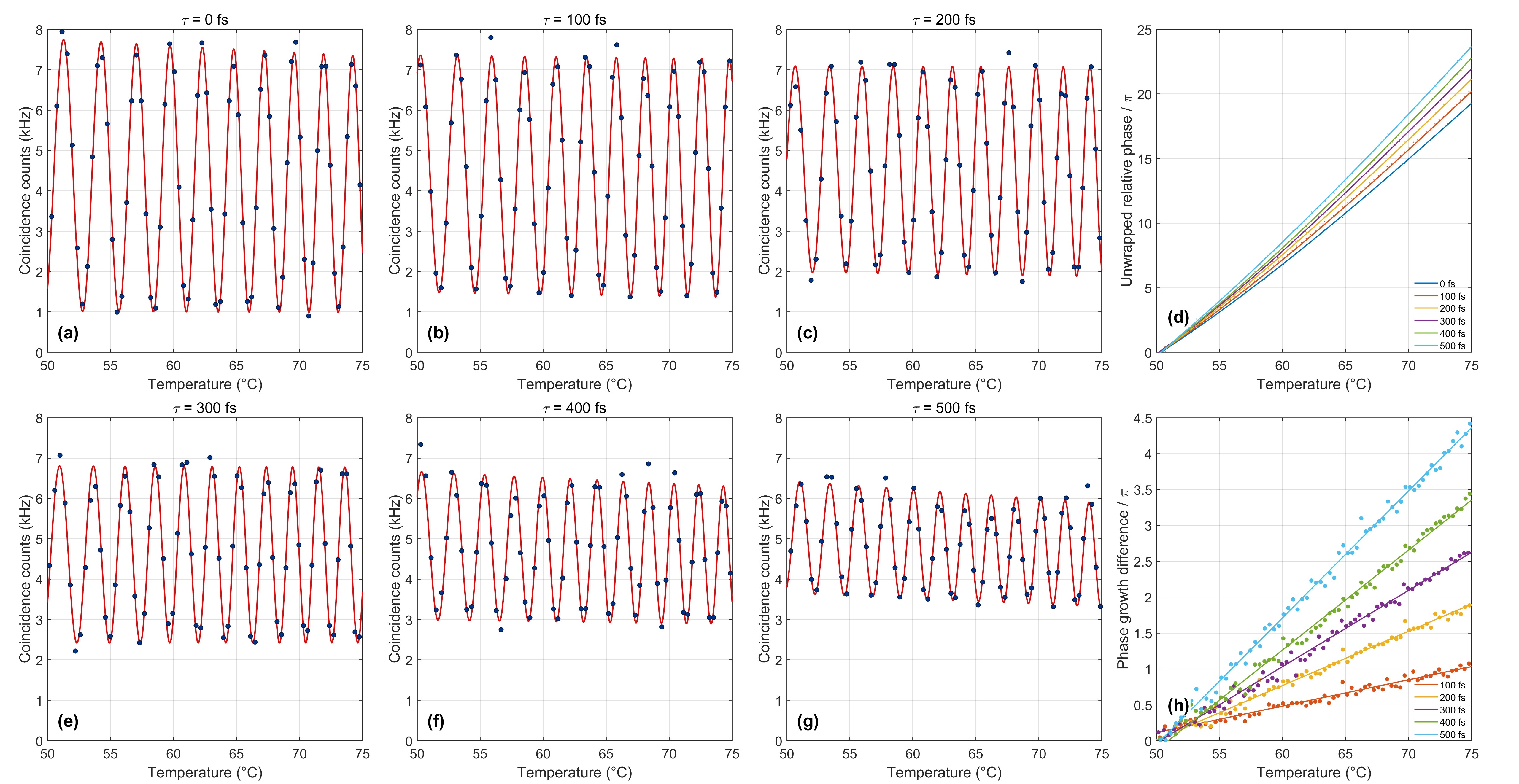}
\vspace{-2mm}
\caption{Experimental demonstration of QSSOCT, and the corresponding phase unwrapping within the coherence time. (a)-(c), (e)-(g) Coincidence counts recorded as a function of crystal temperature over the swept range of \([50^\circ\text{C}, 75^\circ\text{C}]\) at fixed relative time delays of \(\tau = 0.00\text{ fs}\), \(100.07\text{ fs}\), \(200\text{ fs}\), \(300.21\text{ fs}\), \(400.28\text{ fs}\), and \(500\text{ fs}\), respectively. Blue dots denote experimental measurements and red solid curves represent theoretical predictions. As \(\tau \) increases within the single-photon coherence time, the oscillation frequency across the swept temperature range increases proportionally, accompanied by a gradual decrease in interference visibility due to increased temporal distinguishability. (d) Unwrapped phase factors directly extracted from the swept-source interference fringes in (a-c) and (e-g). (h) Background-subtracted unwrapped phase factors obtained using the \(\tau = 0.00\text{ fs}\) curve as the reference baseline to remove the intrinsic wavelength-dependent phase of the cascaded crystals. The distinct linear slopes deterministically encode the unknown time delays \(\tau\), enabling ambiguity-free sensing across the coherence-time envelope.}
\label{figure_4}
\end{figure*}
Thanks to this quantum swept-source, spectrally resolved HOM interference can be observed as shown in Fig. \ref{figure_4}\textcolor{blue}{(a-c,e-g)}, which analogously behave as a sinusoidal oscillation within tunable spectral range. By setting difference relative time delays, it is obvious that the oscillation period of spectrally resolved HOM interference pattern varies. These agree well with the theoretical predictions as shown in Eq. (2). To prevent the nonlinear crystal from damage, we merely shown the HOM interference pattern within the temperature range of [50\(^\degree\)C, 75\(^\degree\)C], which already enables the observation of QSSOCT. In addition, the interference visibility decreases as the relative time delay increases, where the interference visibility can reach 82\% for \(\tau\)=0fs, and then gradually decreased to 33\% for \(\tau\)=500fs. Since QSSOCT aims at simultaneously achieving ultrahigh resolution and wide dynamic range within the coherence time, the increase of relative time delay would cause temporal distinguishability of paired photons such that the interference visibility is decreased, which has been theoretical predicted in Eq. (2). To intuitively observe phase changes, we unwrapped the phase factor as shown in Fig. \ref{figure_4}\textcolor{blue}{(d)}. Due to the preparation of frequency entanglement has a deleterious wavelength-dependent phase in cascaded crystals, we use the spectrally resolved HOM interference for \(\tau\)=0 fs as the background, and thus the phase factor can be shown with subtraction of background as shown in Fig. \ref{figure_4}\textcolor{blue}{(h)}. The unknown time delay to be estimated determines the slop of these phase factors, which can be distinguished deterministically within the coherence time.

While the ultimate resolution limit and dynamic range of QSSOCT has been provided, we further show how to construct a suitable estimator for \(\tau\) based on the observation of biphoton joint spectral distribution as shown in Fig. \ref{figure_4}. Since no prior knowledge is provided, we can apply maximum likelihood estimation (MLE) approach to predict the target parameter. The likelihood function \(\mathcal{L}(\tau)\) is defined from measurement outcomes, whose logarithm can be maximized by using optimization algorithm such that gradient descent to predict the parameter \(\tau\) that we want to infer. In our scheme, the likelihood function is a multinomial distribution is
\begin{equation}
\mathcal{L}(N_0^\Delta,N_1^\Delta,N_2^\Delta|\tau)\propto\Pi_\omega P_0(\Delta,\tau)^{N_0^\Delta}P_1(\Delta,\tau)^{N_1^\Delta}P_2(\Delta,\tau)^{N_2^\Delta},
\end{equation}
where \(N_0^\Delta\), \(N_1^\Delta\), and \(N_2^\Delta\) denote the numbers of events that no, only one and two detectors click for single photons at a difference frequency of \(\Delta\), respectively. The likelihood is extremized as
\begin{equation}
\begin{split}
0&=:(\partial_\tau log\mathcal{L})_{\widetilde{\tau}_{MLE}}\\
&=\sum_\Delta \frac{N_0^\Delta P_0(\Delta,\tau)'}{P_0(\Delta,\tau)}+\frac{N_1^\Delta P_1(\Delta,\tau)'}{P_1(\Delta,\tau)}+\frac{N_2^\Delta P_2(\Delta,\tau)'}{P_2(\Delta,\tau)},
\end{split}
\end{equation}
and solving this equation enables us to predict an optimal estimator as \(\widetilde{\tau}_{MLE}\). Note that \(P_0(\Delta,\tau)\) is independent of \(\tau\), which results in a constant scale factor that is of no relevance to the final calculation of the Fisher information and parameter estimation. Thus, this term can be neglected. Based on the calculation in Eq. (2), we known that \(P_1(\Delta,\tau)'=P_2(\Delta,\tau)'\) such that the likelihood function is simplified as
\begin{equation}
0=\sum_\Delta \frac{N_1^\Delta}{P_1(\Delta,\tau)}+\frac{N_2^\Delta}{P_2(\Delta,\tau)}.
\end{equation}
We note that the values of parameters \(\alpha\), \(\gamma\), \(\sigma_\tau\), and \(\sigma_\Delta\) needs to be separately estimated before the measurement begin.

\section{Conclusion}
In summary, we have proposed and experimentally demonstrated QSSOCT to resolve the long-standing trade-off between measurement precision and ambiguity-free dynamic range within the single-photon coherence time. Theoretically, by utilizing a continuously tunable frequency-entangled biphoton probe state, our protocol achieves the ultimate quantum Cram\(\acute{e}\)r-Rao precision bound of \(\delta\tau = 1/\sqrt{N(4\sigma_\tau^2 + \sigma_\omega^2)}\), dictated by the single-photon coherence time and the maximum tunable spectral range. Meanwhile, sweeping the difference frequency enables deterministic phase unwrapping, thereby preserving an ambiguity-free dynamic range across the entire coherence-time envelope. Experimentally, we realized this quantum swept-source via temperature-tuned spontaneous parametric down-conversion in cascaded type-II nonlinear crystals. By combining Fisher information analysis with maximum likelihood estimation, our scheme accurately extracts unknown time delays and approaches the theoretical precision limit even in the presence of practical photon loss and imperfect visibility. Beyond overcoming temporal resolution bottlenecks in quantum sensing and optical coherence tomography, our approach provides a versatile framework for engineering biphoton spectral-temporal wave functions, offering promising prospects for high-precision quantum metrology and quantum information processing.

The ability to simultaneously achieve ultrahigh temporal resolution, wide dynamic range, and intrinsic dispersion cancellation opens up promising avenues across multiple domains. In biomedical imaging and non-destructive testing, QSSOCT could enable high-axial-resolution depth profiling of photosensitive biological tissues or multilayered nanomaterials at ultra-low photon fluxes without causing photodamage \cite{taylor2016quantum,moreau2019imaging}. Furthermore, integrating our temperature-optically tuned frequency-entangled source onto integrated nanophotonic platforms would pave the way for compact, chip-scale quantum LiDAR and remote ranging sensors \cite{wang2020integrated,kues2017onchip,liu2019enhancing}. More broadly, our framework for dynamically tailoring biphoton spectral-temporal wave functions offers a versatile tool for high-dimensional quantum communication \cite{cozzolino2019high,erhard2020advances}, quantum spectroscopy \cite{dorfman2016nonlinear,mukamel2020roadmap}, and fault-tolerant optical quantum information processing \cite{lukens2017frequency,fabre2020modes}.

\begin{acknowledgments}
This work is supported by the National Natural Science Foundation of China (12574400), the Major Scientific Instrument Program of the National Natural Science Foundation of China (62427818), the Joint Funds of the National Natural Science Foundation of China (U25A20502).
\end{acknowledgments}
\bibliography{apssamp}
\end{document}